\documentclass[%
 aip,
 rsi,
 amsmath,amssymb,floatfix,
 reprint,
 longbibliography
]{revtex4-2}

\usepackage{graphicx}
\usepackage{dcolumn}
\usepackage{bm}
\usepackage{siunitx}
\usepackage[utf8]{inputenc}
\usepackage[T1]{fontenc}
\usepackage{mathptmx}
\usepackage{upgreek}
\DeclareSIPrefix\micro{\ensuremath{\upmu}}{-6}
\usepackage{etoolbox}
\usepackage[colorlinks=true, linkcolor=blue]{hyperref}

\makeatletter
\def\@email#1#2{%
 \endgroup
 \patchcmd{\titleblock@produce}
  {\frontmatter@RRAPformat}
  {\frontmatter@RRAPformat{\produce@RRAP{*#1\href{mailto:#2}{#2}}}\frontmatter@RRAPformat}
  {}{}
}%
\patchcmd{\@affil@script}
  {\ignorespaces#3}
  {\ifnum#1=3\relax\ignorespaces#3\else\mbox{\ignorespaces#3}\fi}
  {}{\PackageError{manuscript}{Affiliation layout patch failed}{Check the REVTeX affiliation macro.}}
\makeatother

\AddToHookNext{shipout/foreground}{%
  \put(306bp,-751bp){\makebox[0pt][c]{\footnotesize
    The following article has been accepted by \textit{Review of Scientific Instruments}.}}%
  \put(306bp,-762bp){\makebox[0pt][c]{\footnotesize
    After it is published, it will be found at \url{https://pubs.aip.org/aip/rsi}.}}%
}

\begin{document}

\title{A compact hollow cylindrical radio-frequency resonator for cryogenic ion traps}

\author{Yi-Fan Zheng}
 \affiliation{ Laboratory of Quantum Information, University of Science and Technology of China, Hefei 230026, China
}%
\affiliation{%
Anhui Province Key Laboratory of Quantum Network, University of Science and Technology of China, Hefei 230026, China
}%
\affiliation{CAS Center For Excellence in Quantum Information and Quantum Physics,
University of Science and Technology of China, Hefei 230026, China}
\affiliation{Hefei National Laboratory, University of Science and Technology of China, Hefei 230088, China}
 
\author{Jin-Ming Cui}%
\affiliation{ Laboratory of Quantum Information, University of Science and Technology of China, Hefei 230026, China
}%
\affiliation{%
Anhui Province Key Laboratory of Quantum Network, University of Science and Technology of China, Hefei 230026, China
}%
\affiliation{CAS Center For Excellence in Quantum Information and Quantum Physics,
University of Science and Technology of China, Hefei 230026, China}
\affiliation{Hefei National Laboratory, University of Science and Technology of China, Hefei 230088, China}
\email {jmcui@ustc.edu.cn}

\author{Yun-Feng Huang}
 \affiliation{ Laboratory of Quantum Information, University of Science and Technology of China, Hefei 230026, China
}%
\affiliation{%
Anhui Province Key Laboratory of Quantum Network, University of Science and Technology of China, Hefei 230026, China
}%
\affiliation{CAS Center For Excellence in Quantum Information and Quantum Physics,
University of Science and Technology of China, Hefei 230026, China}
\affiliation{Hefei National Laboratory, University of Science and Technology of China, Hefei 230088, China}

\author{Chuan-Feng Li}
  \affiliation{ Laboratory of Quantum Information, University of Science and Technology of China, Hefei 230026, China
}%
\affiliation{%
Anhui Province Key Laboratory of Quantum Network, University of Science and Technology of China, Hefei 230026, China
}%
\affiliation{CAS Center For Excellence in Quantum Information and Quantum Physics,
University of Science and Technology of China, Hefei 230026, China}
\affiliation{Hefei National Laboratory, University of Science and Technology of China, Hefei 230088, China}

\author{Guang-Can Guo}
 \affiliation{ Laboratory of Quantum Information, University of Science and Technology of China, Hefei 230026, China
}%
\affiliation{%
Anhui Province Key Laboratory of Quantum Network, University of Science and Technology of China, Hefei 230026, China
}%
\affiliation{CAS Center For Excellence in Quantum Information and Quantum Physics,
University of Science and Technology of China, Hefei 230026, China}
\affiliation{Hefei National Laboratory, University of Science and Technology of China, Hefei 230088, China}

\date{10 December 2026}

\begin{abstract}
We present a compact, hollow cylindrical radio-frequency (RF) resonator for cryogenic ion traps. Its central aperture allows the cold stage supporting the ion trap to extend through the resonator without physical contact, thereby thermally isolating the trapping region from RF-induced heating in the resonator. We also implement a two-step impedance-matching method: the antenna-coil self-inductance and its mutual inductance with the main coil are preset at room temperature, while the residual mismatch after cooldown is corrected solely using an external room-temperature shunt-capacitor array. This approach eliminates the need for voltage-controlled capacitors or other tuning components inside the cryogenic environment. Without an output load, the loaded quality factor increases from 199 at room temperature to 848 near \SI{5}{\kelvin}. With a capacitive load simulating an ion trap mounted on the third (trap) stage, it increases from 225 at room temperature to 677 near \SI{5}{\kelvin}. Due to this capacitive load, the resonance frequency shifts from approximately \SI{47}{\mega\hertz} to \SI{35}{\mega\hertz}. At an RF output power of \SI{2}{\watt} in this loaded configuration, the mean temperature rises by \SI{9.02}{\kelvin} (from \SI{4.81}{\kelvin}) at the second (resonator) stage and by \SI{1.48}{\kelvin} (from \SI{2.68}{\kelvin}) at the trap stage, demonstrating effective thermal isolation.
\end{abstract}

\maketitle

\section{\label{sec:intro}INTRODUCTION}

Trapped ions provide a versatile platform for quantum computing\cite{Debnath2016,Monz2016,Bruzewicz2019}, with architectures proposed for scaling to large quantum processors\cite{Monroe2013,Kielpinski2002} and subsequently demonstrated in a quantum charge-coupled device (QCCD) architecture\cite{Pino2021}, as well as for quantum simulation\cite{Porras2004,Blatt2014,zhang2017,guo2024}, frequency standards\cite{Chwalla2009,Margolis2003}, and quantum networks\cite{kimble2008,Duan2010}. Operating ion traps in cryogenic environments can extend ion lifetimes by improving vacuum conditions\cite{antohi2009cryogenic,Spivey2022} and suppress anomalous heating by reducing electric-field noise\cite{Jaroslaw2008,Monroe2006,Brownnutt2015,Chiaverini2014,Niedermayr2014}. Because electrical connections in a cryostat need to have low thermal conductivity and therefore low electrical conductivity, the resonators have to be operated at the cold stage\cite{brandl2016,Micke2019,dubielzig2021}. For a given trap voltage, a high resonator quality factor ($Q$) reduces the required input power and heat dissipation, while the limited cryostat volume demands a compact design\cite{brandl2016,Gandolfi2012}. However, when the resonator and ion trap are thermally anchored to the same cold stage, the residual radio-frequency (RF) dissipation also heats the trapping region. Cooling changes the resonator impedance, which may require the impedance match to be readjusted after cooldown, motivating active compensation schemes\cite{Schubert2022}. A practical cryogenic resonator should therefore combine compactness and a high $Q$ with thermal isolation from the trap, while allowing the impedance match to be readjusted from room temperature after cooldown.

Here, we present a compact, hollow cylindrical RF resonator based on mutual inductive coupling between the antenna and main coils. The resonator is anchored to the second cold stage (resonator stage) of a three-stage cryostat, while its hollow central aperture allows the third cold stage (trap stage) supporting the ion trap to pass through without physical contact, thereby isolating the trapping region from resonator heating. Impedance matching is implemented in two steps: the antenna-coil self-inductance and its mutual inductance with the main coil are preset at room temperature, and the residual mismatch after cooldown is corrected using a room-temperature shunt-capacitor array outside the cryostat. This approach eliminates the need for voltage-controlled capacitors inside the cryogenic environment.

\section{\label{sec:resonator}RESONATOR ARCHITECTURE AND COIL DESIGN}

\begin{figure*}[!t]
    \centering
    \includegraphics[width=0.9\textwidth]{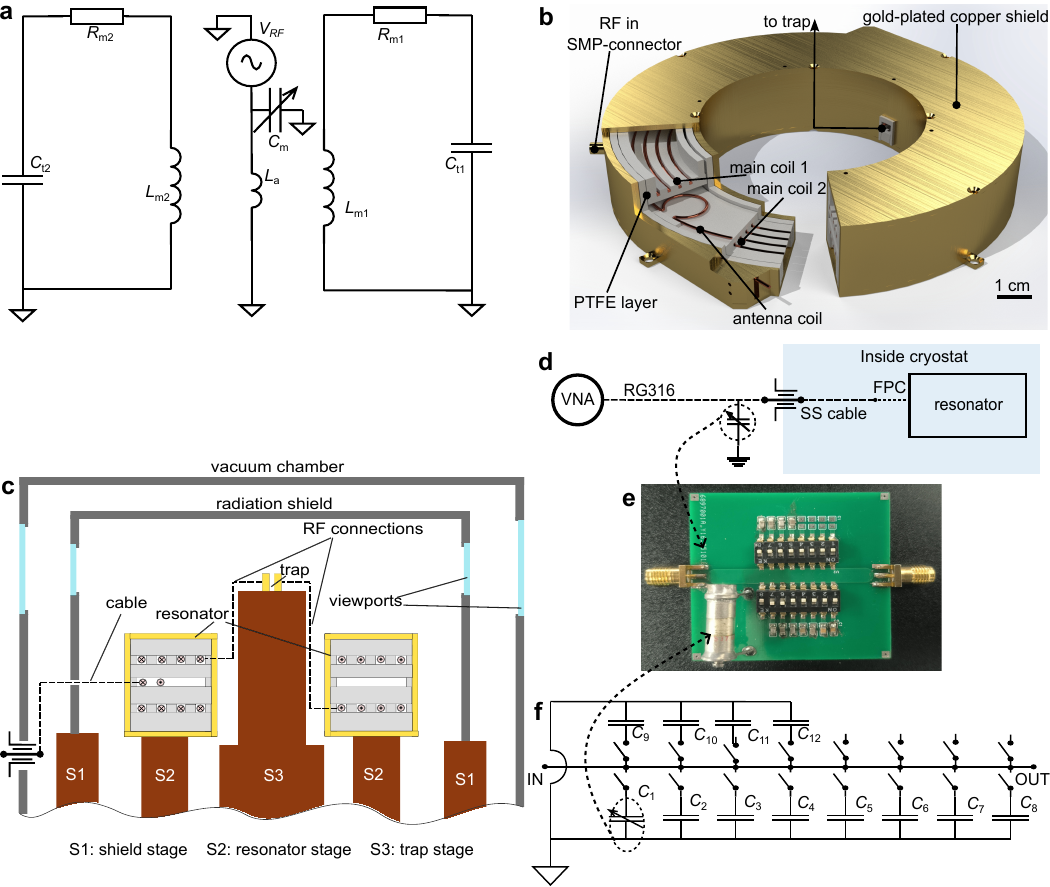}
    \caption{\textbf{a}, Circuit schematic of the dual-coil (bifilar) resonator structure. \textbf{b}, Mechanical layout of the radio-frequency (RF) resonator. The cross-sectional view reveals the internal assembly, featuring an antenna coil and dual main coils rigidly embedded within polytetrafluoroethylene (PTFE) layers. This core structure is enclosed by a hollow cylindrical gold-plated copper shield. The RF input is supplied via a side-mounted subminiature push-on (SMP) connector, while the resonant output is directed to the trap electrodes. \textbf{c}, Schematic of the cryogenic layout and thermal anchoring strategy, where S1, S2, and S3 represent the first (shield), second (resonator), and third (trap) cold stages of the cryostat, respectively. The RF resonator is mechanically and thermally anchored exclusively to the resonator stage (S2), while the trap stage (S3) extends upward through the hollow central aperture, where the ion trap will be housed. The hollow cylindrical design of the resonator allows it to spatially surround the trap region without direct physical contact, effectively decoupling RF-induced Joule heating from the trapping region. \textbf{d}, Schematic of the electrical test setup. The RF signal from the vector network analyzer (VNA) passes through an external room-temperature shunt-capacitor array and enters the cryostat via a feedthrough. Inside the vacuum chamber, a stainless steel (SS) cable and a flexible printed circuit (FPC) are employed to transmit the signal to the resonator while minimizing thermal conduction. \textbf{e}, Photograph of the fabricated printed circuit board (PCB). Several unpopulated pads are intentionally reserved on the board, allowing for the flexible addition of other capacitors in the future to further fine-tune the impedance match. \textbf{f}, Circuit schematic of the shunt-capacitor array. Various capacitors are connected in parallel to ground, where $C_1$ is a continuously tunable capacitor and $C_2$ to $C_{12}$ are fixed-value capacitors. The component values soldered on the experimental PCB are listed in Sec.~\ref{subsec:Q}. The desired total capacitance can be achieved by tuning $C_1$ and closing the corresponding switches.}
    \label{resonator}
\end{figure*}

Figure~\ref{resonator} summarizes the resonator architecture and its integration into the cryogenic system. The design combines a hollow cylindrical enclosure, mutually coupled planar spiral antenna and main coils, and a dual-main-coil configuration for independent direct-current (DC) biasing of the RF electrodes. The room-temperature shunt-capacitor network shown in Figs.~\ref{resonator}(d)--\ref{resonator}(f)
is analyzed in Sec.~\ref{sec:impedance matching}.

The RF resonator has a hollow cylindrical architecture, with the coils and polytetrafluoroethylene (PTFE) structural supports entirely housed within a gold-plated copper shielding enclosure, as illustrated in Fig.~\ref{resonator}(b). The dual-main-coil (bifilar) configuration shown in Fig.~\ref{resonator}(a) allows independent DC biases to be applied to the two RF electrodes for compensation of stray radial electric fields in a blade trap\cite{Berkeland1998,Keller2015}.

The entire assembly is axially symmetric about its vertical axis. The antenna coil is positioned at the resonator mid-plane, while one main coil is situated \SI{4}{\milli\meter} above it. In the dual-main-coil configuration, a second main coil is mounted \SI{4}{\milli\meter} below the antenna coil, mirroring the upper coil. The winding directions of the two main coils are identical to ensure a consistent magnetic-field response. One end of the antenna coil is soldered to a subminiature push-on (SMP) connector for RF input, while the other end is grounded to the cylindrical copper shield. For each spiral main coil, the outer terminal is connected to the shield, while the inner terminal is routed to the corresponding RF electrode of the ion trap. The resonator has an overall height of \SI{28}{\milli\meter}, an outer diameter of \SI{122}{\milli\meter}, and a central clear aperture with a diameter of \SI{66}{\milli\meter}.

The central aperture allows the mechanical support structure of the ion trap, which is anchored to the trap stage (S3), to pass through the resonator without physical contact. The resonator itself is mechanically and thermally anchored exclusively to the resonator stage (S2), as depicted in Fig.~\ref{resonator}(c). This arrangement reduces the transfer of resonator heat to the trap stage and helps preserve its low-temperature stability.

Conventional helical resonators can provide high voltage gain and high quality factors\cite{Siverns2012,Panja2015,PedrosaRodriguez2018}, including at cryogenic temperatures\cite{Poitzsch1996,Pagano2019}, but their relatively large volume can make them difficult to accommodate within the limited space of a cryostat\cite{Gandolfi2012,brandl2016}. To reduce the vertical footprint while utilizing the available lateral space, both the antenna and main coils are implemented using a planar spiral geometry\cite{Mohan1999}.

Structurally, the main coil is wound from a wire with a \SI{1.5}{\milli\meter} diameter and rigidly constrained within precision-machined grooves on a PTFE mount. It is configured with an outer diameter of \SI{112}{\milli\meter}, a winding pitch of \SI{3.5}{\milli\meter}, and a total of 4.5 turns. Given an anticipated trap capacitance of $\sim$\SI{4}{\pico\farad}, the inductance is estimated to be \SI{3.1}{\micro\henry}, corresponding to an expected resonant frequency of approximately \SI{45}{\mega\hertz}. The antenna coil, requiring only a single turn, is formed from a \SI{0.8}{\milli\meter} diameter wire with an outer diameter of \SI{30}{\milli\meter}.

Copper wire is used for the coils to minimize Ohmic losses. Although cooling substantially reduces the DC resistivity of copper\cite{Matula1979}, this reduction does not translate into a comparable decrease in RF loss. At the operating frequency, the current is confined near the conductor surface, and the anomalous skin effect becomes significant under cryogenic conditions\cite{Reuter1948,Chambers1952}. Consequently, the effective RF resistance decreases much less than would be expected from the DC resistivity, limiting the corresponding improvement in the resonator $Q$. A main-coil wire diameter of \SI{1.5}{\milli\meter} was chosen as a compromise between ease of winding and sufficiently low high-frequency alternating-current (AC) resistance.

\section{\label{sec:circuit}CIRCUIT MODEL AND IMPEDANCE MATCHING }
Having established the physical structure and material properties of the resonator, this physical system is now mapped into a lumped-element equivalent circuit. This model is essential to theoretically determine the key factors governing the $Q$-factor, guide the parametric design, and elucidate the underlying mechanism of the two-step impedance matching method.
\subsection{\label{sec:DQ}Quality-factor analysis}

\begin{figure}[!t]
    \centering
   
    \includegraphics[width=\columnwidth]{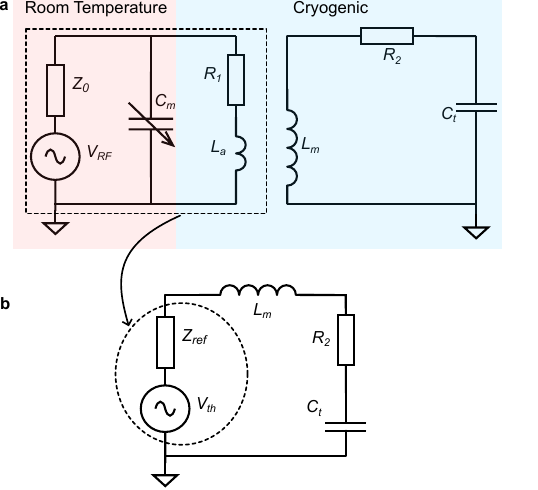}
    \caption{Lumped-element model of the RF resonator. \textbf{a}, Overall inductive coupling circuit.  The red shaded region indicates components maintained at room temperature, while the blue shaded region represents components housed within the cryogenic vacuum environment. The primary circuit contains the RF source $V_{\mathrm{RF}}$, internal impedance $Z_0 = \SI{50}{\ohm}$, matching capacitance $C_{\mathrm{m}}$, antenna coil $L_{\mathrm{a}}$, and overall series resistance $R_1$. The secondary circuit consists of the main coil $L_{\mathrm{m}}$, equivalent resistance $R_2$, and the trap capacitance $C_{\mathrm{t}}$. The mutual inductance is denoted by $M$. \textbf{b}, Secondary equivalent circuit based on Thévenin's  theorem, with the primary circuit simplified into an equivalent voltage $V_{\mathrm{th}}$ and a reflected impedance $Z_{\mathrm{ref}}$.}
    \label{origin_circuit}
\end{figure}

Lumped-element models can be used to characterize the electrical behavior of RF resonators\cite{Siverns2012}. The equivalent circuit for the inductively coupled resonator is illustrated in Fig.~\ref{origin_circuit}(a): The overall circuit is divided into a primary loop circuit (containing the RF source) and a secondary loop circuit (containing the ion trap). Here, $V_{\mathrm{RF}}$ represents the voltage of the RF source, and $Z_0$ is the internal source impedance, which is typically \SI{50}{\ohm}. Note that $C_{\mathrm{m}}$ represents the capacitance of the shunt-capacitor array. For the purpose of deriving the $Q$-factor in this subsection, $C_{\mathrm{m}}$ is temporarily excluded; the complete analysis involving $C_{\mathrm{m}}$ will be addressed in Sec.~\ref{sec:impedance matching}. $R_1$ denotes the overall equivalent series resistance of the entire primary circuit, including the antenna coil and cables, and $L_{\mathrm{a}}$ is the inductance of the antenna coil. For the secondary circuit, $L_{\mathrm{m}}$ denotes the inductance of the main coil, $R_2$ is the equivalent series resistance of the secondary circuit, and $C_{\mathrm{t}}$ represents the capacitance of the ion trap. The mutual inductance between the antenna coil and the main coil is denoted by $M$ (which can be defined as $M = k\sqrt{L_{\mathrm{a}} L_{\mathrm{m}}}$, where $k$ is the coupling coefficient). According to Thévenin's theorem, the primary loop circuit can be modeled as a voltage $V_{\mathrm{th}}$ in series with a reflected impedance $Z_{\mathrm{ref}}$ on the secondary loop circuit, as depicted in Fig.~\ref{origin_circuit}(b).

Through the application of Thévenin's  theorem and subsequent algebraic simplification, the expression for $Z_{\mathrm{ref}}$ can be derived as:

\begin{equation}
    Z_{\mathrm{ref}} = \frac{\omega^2 M^2}{Z_0 + R_1 + j\omega L_{\mathrm{a}}}.
\end{equation}
By rationalizing the denominator, $Z_{\mathrm{ref}}$ can be separated into its real and imaginary components, yielding $Z_{\mathrm{ref}} = R_{\mathrm{ref}} + jX_{\mathrm{ref}}$, where the reflected resistance $R_{\mathrm{ref}}$ and reactance $X_{\mathrm{ref}}$ are explicitly given by:
\begin{align}
    R_{\mathrm{ref}} &= \frac{\omega^2 M^2 (Z_0 + R_1)}{(Z_0 + R_1)^2 + \omega^2 L_{\mathrm{a}}^2}, \label{eq:R_ref} \\
    X_{\mathrm{ref}} &= -\frac{\omega^3 M^2 L_{\mathrm{a}}}{(Z_0 + R_1)^2 + \omega^2 L_{\mathrm{a}}^2}. \label{eq:X_ref}
\end{align}
Consequently, to achieve resonance at the target frequency $\omega_0$, the imaginary part of the whole circuit must vanish, satisfying the condition:
\begin{equation}
    jX_{\mathrm{ref}} + j\omega_0 L_{\mathrm{m}} + \frac{1}{j\omega_0 C_{\mathrm{t}}} = 0. \label{eq:resonance_condition}
\end{equation}
Under this condition, the whole circuit impedance becomes purely resistive. It is worth noting that due to the influence of the antenna coil $L_{\mathrm{a}}$ and the mutual inductance $M$, the actual resonant frequency $\omega_0$ exhibits a slight shift compared to the intrinsic resonant frequency of the uncoupled secondary circuit (where the total reactance of the secondary circuit $X_2(\omega)=\omega L_{\mathrm{m}} - \frac{1}{\omega C_{\mathrm{t}}} = 0$).

Macroscopically, the quality factor is defined as $\omega_0$ times the ratio of the time-averaged stored energy to the time-averaged power dissipated. In the series equivalent circuit of Fig.~\ref{origin_circuit}(b), under weak coupling ($k^2 \ll 1$, so that $|X_{\mathrm{ref}}| \ll \omega_0 L_{\mathrm{m}}$), the reactive energy is stored predominantly in the secondary circuit, so each series resistance channel defines a quality factor given by the ratio of $\omega_0 L_{\mathrm{m}}$ to that resistance. Specifically, the internal (unloaded) quality factor $Q_i$ characterizes the intrinsic dissipation of the secondary resonant circuit ($R_2$), whereas the external quality factor $Q_e$ characterizes the external loading reflected from the primary circuit ($R_{\mathrm{ref}}$):
\begin{equation}
    Q_i \simeq \frac{\omega_0 L_{\mathrm{m}}}{R_2}, \qquad Q_e \simeq \frac{\omega_0 L_{\mathrm{m}}}{R_{\mathrm{ref}}}.
    \label{eq:qi_qe}
\end{equation}
Here, $R_{\mathrm{ref}}$ includes both the power delivered to the source termination $Z_0$ and dissipation in the primary series resistance $R_1$, reducing to pure external-port loading when $R_1 \ll Z_0$. Combining both loss channels gives the loaded quality factor $Q_L$ and the coupling ratio $\beta$:
\begin{align}
    Q_L &= \left(\frac{1}{Q_i} + \frac{1}{Q_e}\right)^{-1} \simeq \frac{\omega_0 L_{\mathrm{m}}}{R_{\mathrm{ref}} + R_2}, \label{eq:q_factor} \\
    \beta &= \frac{Q_i}{Q_e} = \frac{R_{\mathrm{ref}}}{R_2}. \label{eq:beta_def}
\end{align}
Equation~(\ref{eq:q_factor}) indicates that $Q_L$ can be effectively enhanced by minimizing the total resistance $R_{\mathrm{ref}} + R_2$. $R_2$ originates mainly from the intrinsic resistance of the main coil, which is fundamentally dictated by the resistivity of the material. Thus, $R_2$ can be significantly reduced by employing low-resistivity materials for the coil and cooling it to cryogenic temperatures to further decrease its resistivity. Furthermore, the reflected resistance $R_{\mathrm{ref}}$ can be decreased by adopting a smaller mutual inductance $M$. Together, these optimizations lead to a substantial improvement in the loaded quality factor $Q_L$ of the resonator.  Based on the established circuit model, the expected resonance performance is calculated using the following system parameters: $R_1 = \SI{1.0}{\ohm}$, $L_{\mathrm{a}} = \SI{70}{\nano\henry}$, $R_2 = \SI{0.3}{\ohm}$, $L_{\mathrm{m}}=\SI{3.1}{\micro\henry}$, $C_{\mathrm{t}} = \SI{4}{\pico\farad}$, and $M=\SI{10}{\nano\henry}$. Under these conditions, with $Z_0=\SI{50}{\ohm}$, the model yields an impressive theoretical $Q_L$ of up to 2000.

\subsection{\label{sec:impedance matching}Two-step impedance matching}

In typical experimental setups, the internal resistance of the RF source and the characteristic impedance of the coaxial transmission lines are standardized to \SI{50}{\ohm}. This requires an impedance matching network to transform the load impedance of the ion trap to match the \SI{50}{\ohm} source. For the proposed resonator, a practical two-step, coarse-and-fine matching method based on a lumped-element circuit analysis is adopted.

\begin{figure}[!t]
    \centering
    \includegraphics{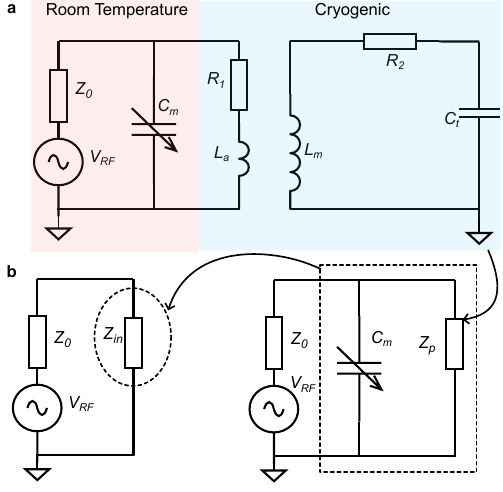}
    \caption{Circuit models for impedance matching. \textbf{a}, Schematic of the circuit incorporating the external shunt-capacitor array to ground $C_{\mathrm{m}}$. The components of the resonator (in the blue shaded region, also the components in cryogenic environment) are reduced to an equivalent impedance $Z_{\mathrm{p}}$. \textbf{b}, Simplified equivalent circuit, illustrating the total input impedance $Z_{\mathrm{in}}$ as the parallel combination of $C_{\mathrm{m}}$ and $Z_{\mathrm{p}}$ (in the dashed box).}
    \label{impedance_m_c}
\end{figure}

For the impedance matching calculation, the circuit is illustrated as Fig.~\ref{impedance_m_c}(a). The components of the resonator (in the blue shaded region) are reduced to an equivalent primary impedance $Z_{\mathrm{p}}$. 

The first step of the method is the room-temperature prematching. At this stage, the external shunt-capacitor array is disengaged ($C_{\mathrm{m}}$ off), and the input impedance is precisely determined by $Z_{\mathrm{p}}$. After some algebra, the expression for $Z_{\mathrm{p}}$ is obtained:
\begin{equation}
\begin{split}
    Z_{\mathrm{p}} &= R_{\mathrm{p}} + jX_{\mathrm{p}} \\
                   &= R_1 + \frac{(\omega M)^2 R_2}{R_2^2 + X_2^2} \\
                   &\quad + j\left[\omega L_{\mathrm{a}} - \frac{(\omega M)^2 X_2}{R_2^2 + X_2^2}\right]. \label{eq:Z_p}
\end{split}
\end{equation}
Equation~\eqref{eq:Z_p} reveals that $Z_{\mathrm{p}}$ is primarily governed by the physical parameters of the antenna coil, namely its self-inductance $L_{\mathrm{a}}$ and its mutual inductance $M$ with the secondary coil. By mechanically adjusting the position and geometry of the antenna coil at room temperature, $L_{\mathrm{a}}$ and $M$ can be tuned to manipulate the impedance locus. 

\begin{figure}[!t]
    \centering
    \includegraphics[width=\columnwidth]{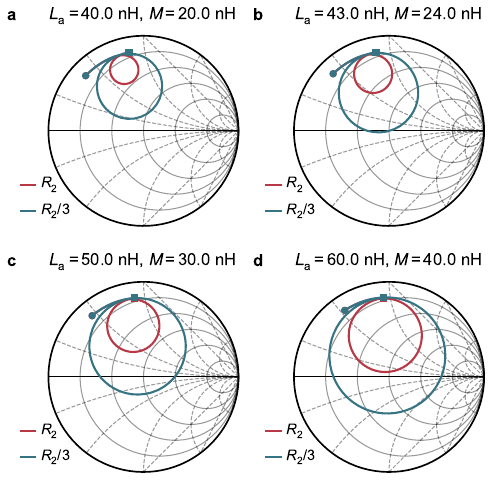}
    \caption{Simulated Smith chart traces of the $S_{11}$ reflection parameter from \SI{42}{\mega\hertz} to \SI{46}{\mega\hertz} under different self-inductance $L_{\mathrm{a}}$ and mutual inductance $M$ configurations: \textbf{a}, $L_{\mathrm{a}} = \SI{40.0}{\nano\henry}$, $M = \SI{20.0}{\nano\henry}$; \textbf{b}, $L_{\mathrm{a}} = \SI{43.0}{\nano\henry}$, $M = \SI{24.0}{\nano\henry}$; \textbf{c}, $L_{\mathrm{a}} = \SI{50.0}{\nano\henry}$, $M = \SI{30.0}{\nano\henry}$; \textbf{d}, $L_{\mathrm{a}} = \SI{60.0}{\nano\henry}$, $M = \SI{40.0}{\nano\henry}$. The red and teal solid traces in each subplot represent the simulated impedance trajectories at room temperature (with equivalent secondary resistance $R_2$) and cryogenic temperature (with $R_2/3$), respectively. The solid circles and squares denote the start (\SI{42}{\mega\hertz}) and end (\SI{46}{\mega\hertz}) frequencies, respectively.}
    \label{fig:simulation}
\end{figure}

To theoretically elucidate this prematching mechanism, the traces of the complex reflection coefficient $S_{11}$ under different $L_{\mathrm{a}}$ and $M$ configurations are simulated, as plotted in Fig.~\ref{fig:simulation}. By conceptually reducing the secondary equivalent resistance to one-third of its typical value ($R_2/3$) to model the cryogenic low-loss condition, it is observed that the resonance circle naturally expands upon cooling. While a specific parameter combination, such as that in Fig.~\ref{fig:simulation}(b), might theoretically expand to pass directly through the \SI{50}{\ohm} origin upon cooling, relying solely on this is practically unfeasible because the exact decrease in resistance is subject to experimental uncertainty and, more importantly, this idealized model does not account for the mechanical deformations of the resonator induced by thermal contraction at cryogenic temperatures. Consequently, $L_{\mathrm{a}}$ and $M$ cannot be tuned to precisely ``perfect'' or arbitrarily small values; instead, a conservative safety margin must be applied by intentionally selecting values slightly larger than those required for an exact match, as in Figs.~\ref{fig:simulation}(c) and \ref{fig:simulation}(d). This deliberate over-expansion ensures that the cryogenic locus will robustly encompass the \SI{50}{\ohm} origin regardless of unmodeled thermal deformations.

To verify this prematching margin before cooldown, the room-temperature $S_{11}$ reflection locus with $C_{\mathrm{m}}$ off is measured on a Smith chart and fitted to the circuit model (including the feedline response) to extract the effective circuit parameters, including $L_{\mathrm{a}}$, $M$, and the room-temperature secondary resistance $R_2$. Holding the remaining parameters fixed and replacing $R_2$ by $R_2/3$ as a conservative empirical estimate projects the expected cryogenic locus. Our target criterion before cooldown is that this projected locus enclose the \SI{50}{\ohm} match point; if it remains far from that point, the antenna coil is readjusted and the room-temperature check is repeated.

\begin{figure*}[!t]
    \centering
    \includegraphics[width=\textwidth]{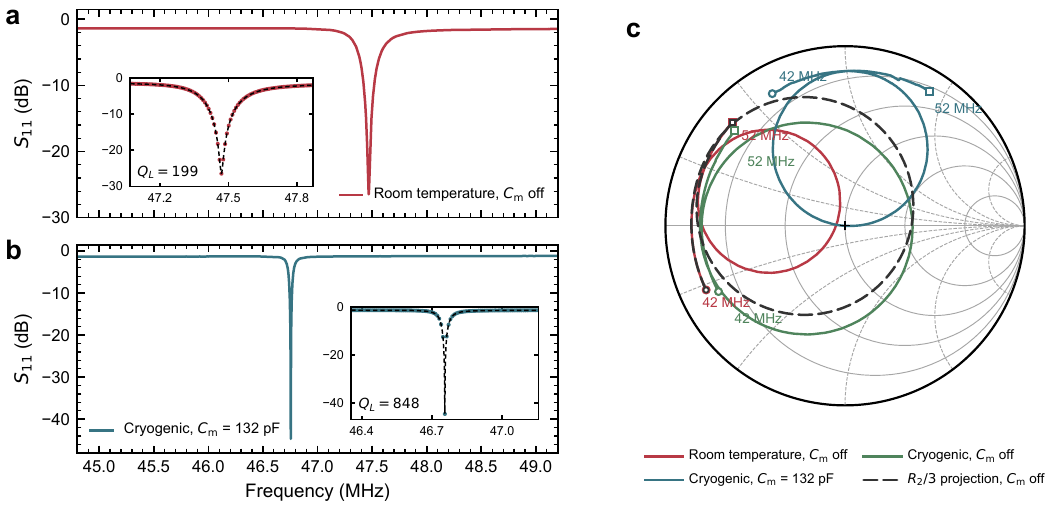}
    \caption{Measured reflection of the resonator without an output load. \textbf{a}, Reflection coefficient $S_{11}$ at room temperature with the shunt array disengaged. \textbf{b}, Measured response at approximately \SI{5}{\kelvin} after adjusting the room-temperature shunt-capacitor array to \SI{132}{\pico\farad}. The insets compare the measured responses with the common complex-response fits (dashed black curves), giving $Q_L=199$ and $848$, respectively. The fitted resonance frequencies are \SI{47.458}{\mega\hertz} and \SI{46.754}{\mega\hertz}; these are distinguished from the measured reflection minima. \textbf{c}, Smith chart of the measured $S_{11}$ loci with the shunt array disengaged at room temperature (red) and at cryogenic temperature (green), the dashed $R_2/3$ projection from the room-temperature ($C_{\mathrm{m}}$ off) sweep in (a), and the cryogenic locus after impedance matching (blue), over the \SIrange{42}{52}{\mega\hertz} sweep. Circles and squares mark \SI{42}{\mega\hertz} and \SI{52}{\mega\hertz}, respectively, and the cross marks \SI{50}{\ohm}.}
    \label{ab}
\end{figure*}

Once the prematching is validated and the system is cooled to cryogenic temperatures, the resonance circle expands to encompass the \SI{50}{\ohm} center, and the second step, fine-tuning with the external shunt-capacitor array, is initiated. As illustrated in Fig.~\ref{impedance_m_c}(b), the total input impedance $Z_{\mathrm{in}}$ is the parallel combination of $Z_{\mathrm{p}}$ and $C_{\mathrm{m}}$, which is most conveniently expressed in admittance form:
\begin{equation}
\begin{split}
    Y_{\mathrm{in}} = \frac{1}{Z_{\mathrm{in}}} &= \frac{1}{Z_{\mathrm{p}}} + j\omega C_{\mathrm{m}} \\
    &= G_{\mathrm{p}} + j\left(B_{\mathrm{p}} + \omega C_{\mathrm{m}}\right),
\end{split}
\label{eq:Z_in_full}
\end{equation}
where $G_{\mathrm{p}} = R_{\mathrm{p}}/(R_{\mathrm{p}}^2 + X_{\mathrm{p}}^2)$ and $B_{\mathrm{p}} = -X_{\mathrm{p}}/(R_{\mathrm{p}}^2 + X_{\mathrm{p}}^2)$ are the conductance and susceptance of the unmatched branch $Z_{\mathrm{p}}$. From Eq.~\eqref{eq:Z_in_full}, adding $C_{\mathrm{m}} > 0$ leaves $G_{\mathrm{p}}$ unchanged and shifts only the susceptance by $+\omega C_{\mathrm{m}}$. Achieving a \SI{50}{\ohm} match ($Y_{\mathrm{in}} = 1/Z_0$) therefore requires $G_{\mathrm{p}} = 1/Z_0$ and $B_{\mathrm{p}} < 0$ (inductive reactance, $X_{\mathrm{p}} > 0$) at the connection point of $C_{\mathrm{m}}$ in Fig.~\ref{impedance_m_c}(b), with $C_{\mathrm{m}} = -B_{\mathrm{p}}/\omega$. Geometrically on the Smith chart, this locus is the upper semicircle of the constant-conductance circle $G_{\mathrm{p}} = 1/Z_0$, connecting the \SI{50}{\ohm} center ($S_{11} = 0$) to the outer boundary ($S_{11} = -1$). Because all passive resonance loci lie inside $|S_{11}| < 1$, a closed cryogenic locus enclosing the \SI{50}{\ohm} center is guaranteed to intersect this semicircle regardless of phase rotation from the cryogenic feedline, allowing $C_{\mathrm{m}}$ (within the array's tuning range) to move the intersection directly to \SI{50}{\ohm}. In experiments, the coaxial cable between the measurement port and the shunt-capacitor array rotates the entire measured Smith chart, including this matchable arc, around the \SI{50}{\ohm} center, shifting the apparent quadrant in which the locus moves toward \SI{50}{\ohm} without affecting the match itself.

\section{\label{sec:measures}EXPERIMENTAL CHARACTERIZATION}
The measurements were performed in a closed-cycle cryostat (PHY-Scryo-S500, Physike Technology Co., Ltd., Beijing, China). According to the manufacturer, the third-stage cold plate (trap stage) has a typical cooling capacity of \SIrange{250}{300}{\milli\watt} at \SI{4.2}{\kelvin}.

The vacuum pressure was measured with a Pfeiffer Vacuum PKR~251 gauge (DN40) mounted at the turbomolecular pump outside the cryostat. An approximately \SI{1.5}{\meter} long bellows connected the pump to the cryostat pumping line. The opening of this line on the cryostat side was approximately \SI{32}{\centi\meter} from the cold-stage assembly. Under cryogenic operating conditions with the RF drive off, the pump-side gauge read $1.87\times10^{-6}\,\mathrm{Pa}$. At an RF output power of \SI{2}{\watt}, the displayed pressure fluctuated between $1.87\times10^{-6}$ and $2.04\times10^{-6}\,\mathrm{Pa}$.

The same resonator assembly was characterized in two separate cooldowns: first without an output load (Sec.~\ref{subsec:Q}), and then with a capacitive load simulating an ion trap mounted on the trap stage (Sec.~\ref{subsec:loaded}). The complex reflection coefficient $S_{11}$ was measured using a vector network analyzer (VNA)\cite{Petersan1998,Kajfez2003,Gregory2021}. The RF power-loading test was performed in this loaded configuration (Sec.~\ref{subsec:temperature}).

\subsection{\label{subsec:Q}RF characterization without an output load}

The experimental setup for the $S_{11}$ measurement is shown in Fig.~\ref{resonator}(d). A VNA with an internal impedance of \SI{50}{\ohm} was utilized to measure the reflection coefficient $S_{11}$. The VNA was connected via a \SI{1}{\meter} RG316 coaxial cable to a printed circuit board (PCB) housing an external shunt-capacitor array, which features SubMiniature version A (SMA) connectors soldered at both ends. The output port of this PCB is directly interfaced with the SMA feedthrough of the cryostat using an adapter. Within the cryostat, a $\sim$\SI{30}{\centi\meter} stainless steel (SS) coaxial cable is employed; stainless steel was specifically selected to suppress thermal conduction, albeit at the expense of increased RF attenuation. The distal end of this SS cable transitions to an SMP connector, ultimately connecting to the resonator situated on the resonator stage via a \SI{15}{\centi\meter} flexible printed circuit (FPC) microstrip line.

\begin{table*}[!t]
\caption{Complex $S_{11}$ fit results for the three measurement states without an output load. The cryogenic measurements were taken near \SI{5}{\kelvin}. The effective internal and external quality factors and coupling ratios are derived using the normalized one-port approximation described in the text.}
\label{tab:q_comparison}
\begin{ruledtabular}
\begin{tabular}{lrrrrr}
Measurement state & $f_L$ (MHz) & $Q_L$ & $\beta_{\mathrm{eff}}$ & $Q_{i,\mathrm{eff}}$ & $Q_{e,\mathrm{eff}}$\\
\hline
Room temperature, before impedance matching & 47.458 & 199 & 0.9 & 378 & 419\\
Cryogenic, before impedance matching & 46.744 & 528 & 2.8 & 2000 & 717\\
Cryogenic, after impedance matching & 46.754 & 848 & 1.0 & 1699 & 1695\\
\end{tabular}
\end{ruledtabular}
\end{table*}

The architecture of the PCB, as illustrated in Figs.~\ref{resonator}(e) and \ref{resonator}(f), consists of an external shunt-capacitor array with 11 fixed-value capacitors ($C_2$ to $C_{12}$: three \SI{12}{\pico\farad}, three \SI{22}{\pico\farad}, and single \SI{47}{\pico\farad}, \SI{100}{\pico\farad}, \SI{220}{\pico\farad}, \SI{470}{\pico\farad}, and \SI{820}{\pico\farad} high-stability NP0 capacitors) and a single trimmer variable capacitor ($C_1$, GGC12000, \SIrange{0.2}{12}{\pico\farad}) connected in parallel to ground. Selectively engaging the fixed capacitors via dedicated switches provides discrete combinations up to \SI{1759}{\pico\farad} with steps no larger than \SI{12}{\pico\farad}, so combining them with $C_1$ provides essentially continuous fine-tuning from \SI{0.2}{\pico\farad} to \SI{1771}{\pico\farad}.

Without an output load, the resonator was initially prematched at room temperature with the external shunt array disengaged ($C_{\mathrm{m}}$ off), following the two-step matching method established in Sec.~\ref{sec:circuit}. The initial room-temperature response is shown by the red traces in Figs.~\ref{ab}(a) and \ref{ab}(c). Fitting this room-temperature sweep to the circuit model (yielding an effective $R_2 = \SI{2.36}{\ohm}$) and projecting the cryogenic locus with $R_2/3$, shown as the dashed curve in Fig.~\ref{ab}(c), gave a locus enclosing the \SI{50}{\ohm} point, satisfying the prematching criterion before cooldown. During cooldown, the shunt array remained disengaged, and the measured resonance locus expanded, as shown by the green trace in Fig.~\ref{ab}(c). At approximately \SI{5}{\kelvin}, the total shunt capacitance provided by the room-temperature matching PCB was adjusted to \SI{132}{\pico\farad} to restore impedance matching, producing the blue traces in Figs.~\ref{ab}(b) and \ref{ab}(c). The measured reflection minimum shifts from \SI{47.469}{\mega\hertz} at room temperature to \SI{46.739}{\mega\hertz} at cryogenic temperature before impedance matching and \SI{46.755}{\mega\hertz} after matching. Cooling changes the resonator geometry and electrical parameters through thermal contraction\cite{Simon1992}. The final measured minimum of $20\log_{10}|S_{11}|$ is below \SI{-40}{\decibel}, indicating a close impedance match at the measurement reference plane.

To separate the increase in $Q_L$ caused by reduced internal loss at cryogenic temperature from that caused by changes in external coupling, we fitted the three complex $S_{11}$ datasets measured above (room temperature with $C_{\mathrm{m}}$ off, cryogenic temperature near \SI{5}{\kelvin} with $C_{\mathrm{m}}$ off, and cryogenic temperature with $C_{\mathrm{m}} = \SI{132}{\pico\farad}$) over a $\pm\SI{400}{\kilo\hertz}$ window around each reflection minimum using the delay-inclusive single-pole model of Ref.~\onlinecite{Gregory2021},
\begin{equation}
\begin{split}
    \widehat{S}_{11}(f) ={}& e^{-j2\pi(f-f_c)\tau} \\
    &\times \left[a + \frac{c}{1 + 2jQ_L(f-f_L)/f_L}\right],
\end{split}
\label{eq:complex_s11_fit}
\end{equation}
where $a$ and $c$ are complex background and resonant coefficients, $\tau$ is the electrical delay, $f_c$ is a fixed reference frequency, and $f_L$ is the fitted loaded resonance frequency. After removing the delay and normalizing by $a$, the circle diameter is $d = |c/a|$. Under the ideal one-port normalization approximation (neglecting dissipative coupling and residual coupling reactance), the coupling ratio and internal and external quality factors are extracted as\cite{Gregory2021}
\begin{equation}
\begin{split}
    \beta_{\mathrm{eff}} &= \frac{d}{2 - d}, \\
    Q_{i,\mathrm{eff}} &= Q_L(1 + \beta_{\mathrm{eff}}), \qquad Q_{e,\mathrm{eff}} = \frac{Q_{i,\mathrm{eff}}}{\beta_{\mathrm{eff}}},
\end{split}
\label{eq:extracted_q}
\end{equation}
with the results summarized in Table~\ref{tab:q_comparison}. Here, $\beta_{\mathrm{eff}}$, $Q_{i,\mathrm{eff}}$, and $Q_{e,\mathrm{eff}}$ represent experimentally fitted effective parameters, distinguishing them from the idealized circuit-model parameters $\beta$, $Q_i$, and $Q_e$ defined in Sec.~\ref{sec:DQ}.

\begin{figure*}[!t]
    \centering
    \includegraphics[width=\textwidth]{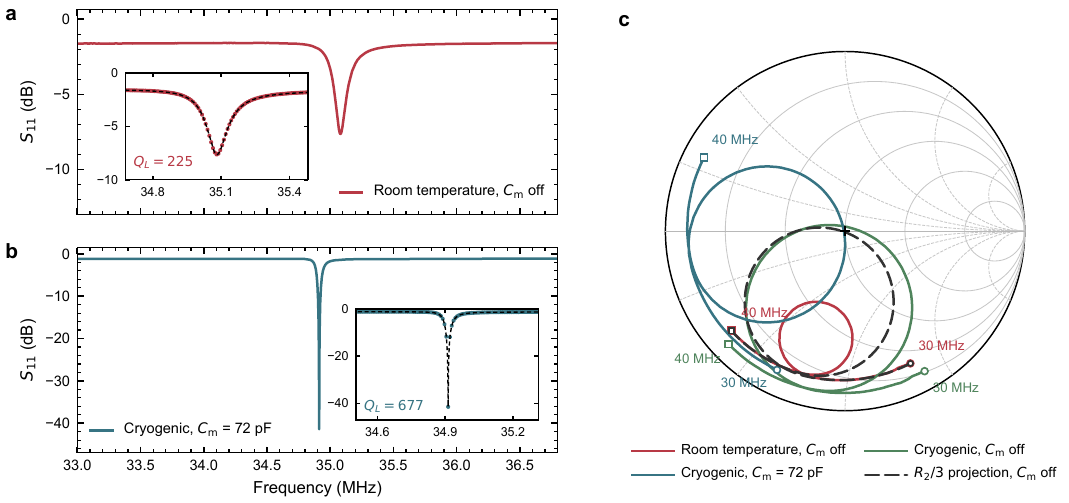}
    \caption{Measured reflection of the resonator with the representative capacitive load. \textbf{a}, Room-temperature reflection with the shunt array disengaged. \textbf{b}, Cryogenic reflection after impedance matching with the shunt-capacitor array adjusted to \SI{72}{\pico\farad}. The insets compare the measured responses (colored markers) with the complex-response fits (dashed curves) and report the fitted $Q_L$. \textbf{c}, Smith chart of the room-temperature and both cryogenic sweeps over \SIrange{30}{40}{\mega\hertz}, including the dashed $R_2/3$ projection from the room-temperature ($C_{\mathrm{m}}$ off) sweep in (a). Open circles and squares mark \SI{30}{\mega\hertz} and \SI{40}{\mega\hertz}, respectively. The cross marks \SI{50}{\ohm}.}
    \label{fig:loaded_s11}
\end{figure*}

Table~\ref{tab:q_comparison} shows how temperature and external coupling govern $Q_{i,\mathrm{eff}}$ and $Q_{e,\mathrm{eff}}$ separately. Cooling to near \SI{5}{\kelvin} with $C_{\mathrm{m}}$ off reduces internal RF loss, raising $Q_{i,\mathrm{eff}}$ from 378 to 2000, whereas $Q_{e,\mathrm{eff}}$ increases by a smaller factor, from 419 to 717; consequently, the resonator shifts from undercoupling ($\beta_{\mathrm{eff}} = 0.9$) to overcoupling ($\beta_{\mathrm{eff}} = 2.8$), giving $Q_L = 528$. Adjusting $C_{\mathrm{m}}$ to \SI{132}{\pico\farad} then weakens the external coupling, increasing $Q_{e,\mathrm{eff}}$ to 1695 to restore near-critical coupling ($\beta_{\mathrm{eff}} = 1.0$) and raise $Q_L$ to 848. Meanwhile, the shift in $Q_{i,\mathrm{eff}}$ (from 2000 to 1699) does not indicate a change in bare-coil loss, but reflects the altered impedance seen by the lossy feedline and primary circuit under the normalized one-port extraction.

\subsection{\label{subsec:loaded}RF characterization with an output load}

The representative capacitive load was formed at the end of a \SI{170}{\milli\meter} long, two-layer FPC that ran from the resonator output to the trap stage. The copper trace was \SI{4}{\milli\meter} wide, the total FPC thickness was \SI{0.11}{\milli\meter}, and the copper was \SI{12}{\micro\meter} thick per layer. Approximately \SI{5}{\milli\meter} of the FPC end overlapped a sapphire spacer that was \SI{10}{\milli\meter} long, \SI{8}{\milli\meter} wide, and \SI{1}{\milli\meter} thick. The copper trace and the grounded stage formed the capacitive termination across the sapphire.

To simplify the loaded test, the antenna coil from the no-load test in Sec.~\ref{subsec:Q} was retained with its self-inductance $L_{\mathrm a}$ unchanged. The cryogenic Smith locus was projected from the room-temperature data in Fig.~\ref{fig:loaded_s11}(a), using $R_2/3$ as a conservative estimate of the cryogenic secondary resistance. The \SI{50}{\ohm} point lay slightly outside the projected locus in Fig.~\ref{fig:loaded_s11}(c), but the projected reflection minimum was below \SI{-40}{\decibel}, so cooldown proceeded directly without readjusting the antenna coil. To obtain additional tuning margin and ensure cryogenic impedance matching, the antenna coil should be adjusted before cooldown so that the projected locus encloses the \SI{50}{\ohm} point.

With the external shunt array disengaged, the reflection minimum at cryogenic temperature shifted from \SI{46.739}{\mega\hertz} without an output load to \SI{34.905}{\mega\hertz} with the FPC installed. Taking these frequencies as approximations to the mode resonance and assuming $L_{\mathrm m}\simeq\SI{3.1}{\micro\henry}$ in both configurations, the lumped inductor--capacitor ($LC$) model gives an increase of approximately \SI{3}{\pico\farad} in effective capacitance, including the contributions from the FPC and its termination.

The measured cryogenic locus with $C_{\mathrm{m}}$ off enclosed the \SI{50}{\ohm} point. Adjusting $C_{\mathrm{m}}$ to \SI{72}{\pico\farad} brought the resonator closer to critical coupling, reducing the measured minimum of $20\log_{10}|S_{11}|$ to below \SI{-40}{\decibel}. Applying the same complex-response fit used in Sec.~\ref{subsec:Q} to the matched cryogenic state yielded $f_L = \SI{34.910}{\mega\hertz}$, $Q_L = 677$, $\beta_{\mathrm{eff}} = 1.0$, $Q_{i,\mathrm{eff}} = 1351$, and $Q_{e,\mathrm{eff}} = 1357$. Thus, both without an output load and with the capacitive load simulating an ion trap, the room-temperature prematching check enabled the external shunt-capacitor array to achieve a measured minimum of $20\log_{10}|S_{11}|$ below \SI{-40}{\decibel}, confirming the reliability of the two-step matching method.

\subsection{\label{subsec:temperature}Thermal isolation under RF loading}

\begin{figure}[!htbp]
    \centering
    \includegraphics[width=\columnwidth]{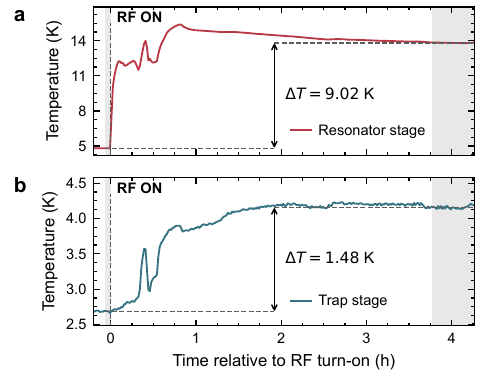}
    \caption{Temperature response with the representative capacitive load installed. Panels \textbf{a} and \textbf{b} show the temperatures of the resonator stage and the trap stage, respectively. The external shunt array was initially set to \SI{72}{\pico\farad} and adjusted during heating. The curves show \SI{1}{\minute} averages. The vertical dashed lines mark the estimated turn-on time at an RF output power of \SI{2}{\watt}. Shaded regions indicate the intervals used to calculate the pre-drive steady-state mean (\SI{4}{\minute} before turn-on) and the final stabilized RF-on mean (226--256~min after turn-on). Horizontal dashed lines mark the corresponding means, and arrows show the differences between them.}
    \label{fig:loaded_power}
\end{figure}

This test assessed thermal isolation between the resonator stage and the trap stage, which carries the representative capacitive load. An RF signal generator and amplifier replaced the VNA, and a directional coupler (ZDC-20-1) and a spectrum analyzer were used to monitor reflected power. Once the resonance had been located at low power with \SI{72}{\pico\farad} of external shunt capacitance, the RF output power was set to \SI{2}{\watt}.

As the resonator warmed under RF drive, the drive frequency was adjusted to maximize power transfer to the resonator. Once the resonator reached the elevated temperature, \SI{60}{\pico\farad} was switched out of the external shunt array to maintain the match. The transient peaks and dips in Fig.~\ref{fig:loaded_power} occurred during the frequency and capacitance adjustments.

Figure~\ref{fig:loaded_power} compares the mean steady-state temperature before RF turn-on with the final stabilized temperature under continuous \SI{2}{\watt} RF drive. While the resonator-stage temperature rose from \SI{4.81}{\kelvin} to \SI{13.82}{\kelvin} ($\Delta T = \SI{9.02}{\kelvin}$), the trap-stage temperature increased from \SI{2.68}{\kelvin} to \SI{4.16}{\kelvin} ($\Delta T = \SI{1.48}{\kelvin}$), remaining near the nominal \SI{4.2}{\kelvin} operating temperature of typical closed-cycle helium cryocoolers. This contrast confirms effective thermal isolation between the resonator stage and the trap stage under RF loading.

With an installed ion trap, the thermal response will also depend on the electrode assembly and the final RF connections.

\section{\label{sec:conclusions}CONCLUSIONS}
In summary, we have demonstrated a compact, hollow cylindrical RF resonator for cryogenic ion traps. We conducted two cryogenic RF characterizations, both of which verified the reliability of the convenient two-step impedance matching method. The corresponding loaded quality factors reached $Q_L = 848$ without an output load and $677$ with a capacitive load. Furthermore, the \SI{2}{\watt} RF power-loading test demonstrated effective thermal isolation: while the resonator-stage temperature rose from \SI{4.81}{\kelvin} to \SI{13.82}{\kelvin}, the trap-stage temperature increased from \SI{2.68}{\kelvin} to \SI{4.16}{\kelvin}. This compact, thermally isolated architecture with convenient two-step impedance matching provides a practical and readily adaptable RF drive solution for cryogenic ion-trap systems.

\begin{acknowledgments}
This work was supported by the National Key Research and Development Program of China (Grant No.~2025YFF0515502), the National Natural Science Foundation of China (Grants No.~11734015 and No.~12204455), the Quantum Science and Technology-National Science and Technology Major Project (Grants No.~2021ZD0301604 and No.~2021ZD0301200), the Key Research Program of Frontier Sciences, CAS (Grant No.~QYZDY-SSWSLH003), and the Anhui Provincial Natural Science Foundation, China (Grant No.~2508085MA005).
\end{acknowledgments}

\section*{AUTHOR DECLARATIONS}

\subsection*{Conflict of Interest}

The authors have no conflicts to disclose.

\subsection*{Author Contributions}

Yi-Fan Zheng: Conceptualization (equal); Data curation (equal); Formal analysis (equal); Methodology (equal); Writing--original draft (equal); Writing--review \& editing (equal); Validation (lead).

Jin-Ming Cui: Conceptualization (equal); Writing--original draft (equal); Writing--review \& editing (equal).

Yun-Feng Huang: Funding acquisition (equal);
Project administration (equal); Supervision (equal);
Writing--review \& editing (equal).

Chuan-Feng Li: Funding acquisition (equal);
Project administration (equal); Supervision (equal);
Writing--review \& editing (equal).

Guang-Can Guo: Funding acquisition (equal);
Project administration (equal); Supervision (equal);
Writing--review \& editing (equal).

\section*{DATA AVAILABILITY}

The data that support the findings of this study are available from the corresponding author upon reasonable request.

\bibliography{article}

\end{document}